# Symplectic neural network surrogate modeling of nonlinear magnetic elements for particle tracking

Ruichun Li,[1] Qinglei Zhang,[1,*] Weijie Fan,[1] and Chao Feng[1]

*[1]Shanghai Synchrotron Radiation Facility, Shanghai Advanced Research Institute, Chinese Academy of Sciences, Shanghai 201204, China*

Particle tracking is a fundamental technique for accelerator beam dynamics studies. Conventional approaches to particle tracking in complex nonlinear magnetic fields face a trade-off between symplecticity and computational efficiency: some methods do not guarantee exact symplecticity, while those designed to preserve it may incur substantial computational costs. To address these challenges, this study develops a surrogate model based on symplectic neural networks (SympNets) to directly learn the phase-space transfer maps of magnetic elements. Unlike conventional neural-network-based surrogate models, the proposed model preserves the symplectic structure of the learned maps, enabling symplectic particle tracking over long-term iterations. The LA-SympNets architecture is composed of alternating linear and nonlinear symplectic maps, each of which satisfies the symplectic condition. The proposed method is first validated using a simple nonlinear magnetic lattice. It is then applied to a superconducting wiggler with a complex three-dimensional magnetic field in a storage ring coherent light source. A surrogate model is constructed to learn the wiggler's phase-space transfer map and is subsequently employed for long-term particle tracking. The results demonstrate that the SympNets model accurately reproduces the particle phase-space evolution. Furthermore, multi-particle tracking tests demonstrate that the surrogate model offers promising computational efficiency in the long-term tracking of large particle ensembles. Overall, this study demonstrates the feasibility of applying symplectic neural networks to particle tracking through complex nonlinear magnets and provides an efficient approach to long-term beam-dynamics simulations involving large particle ensembles while preserving the symplectic structure.

## I. INTRODUCTION

As advanced light sources evolve toward lower emittance, higher brightness, and greater stability, beam dynamics studies face the combined challenges of longer tracking times, larger particle numbers, and more complex magnetic field structures. Particularly, in fourth-generation synchrotron radiation sources — including storage-ring-based fully coherent light sources and storage ring light sources for extreme-ultraviolet lithography[1-4] — complex nonlinear elements such as combined-function magnets and superconducting damping wigglers significantly increase the computational complexity of particle tracking. Conventional codes such as ELEGANT[5], MAD-X[6], and TRACY[7] provide well-established physical models and reliable numerical implementations; however, their computational cost increases as calculations are extended to large particle ensembles, long-term tracking, and parameter scans.

A storage-ring-based fully coherent EUV light source based on the angular dispersion-induced microbunching (ADM) scheme has been proposed to combine the high repetition rate of storage rings with the generation of fully coherent short-wavelength radiation[1]. Such a source is particularly attractive for applications requiring both high photon flux and high energy resolution, including high-resolution angle-resolved photoemission spectroscopy (ARPES)[8]. Compared with conventional free-electron lasers (FELs), storage rings can provide high-repetition-rate operation with relatively long and stable electron bunches.

In the ADM scheme, an electron bunch with ultralow vertical emittance is extracted from the storage ring and transported through a bypass line, where transverse–longitudinal coupling is employed to generate microbunching. Specifically, the electron beam undergoes energy modulation in a modulator undulator, and the subsequent dispersive transport converts the induced phase-space correlations into a microbunched distribution. Coherent high-harmonic EUV radiation is then generated in the radiator sections. A downstream demodulation section is incorporated to reverse the energy modulation and minimize the associated beam-quality degradation before the beam is reinjected into the storage ring. Although the demodulation process mitigates the modulation-induced energy spread, the bypass transport can still increase the vertical emittance. The beam quality is therefore further restored through strong synchrotron radiation damping in the storage ring before the next extraction. Consequently, the damping performance of the storage ring plays a critical role in determining the achievable repetition rate of the coherent radiation source.

*Contact author: zhangql@sari.ac.cn

To meet these requirements, the proposed damping ring adopts a double-bend achromat (DBA) lattice with a circumference of 172.8 m and a beam energy of 1.4 GeV. The ring consists of four superperiods, each comprising four DBA cells and three superconducting damping wigglers, giving a total of 16 DBA cells and 12 wigglers. The high-field wigglers substantially enhance synchrotron radiation losses, thereby reducing the transverse damping times and helping to achieve a low equilibrium emittance[9]. Importantly, these superconducting wigglers are not merely conventional insertion devices but essential components of the storage-ring lattice. Their complex three-dimensional magnetic-field distributions introduce significant vertical focusing effects and wiggler-induced dispersion, which influence the lattice optics, equilibrium emittance, and nonlinear beam dynamics. Accordingly, the nonlinear beam-dynamics optimization of the proposed lattice employs the full three-dimensional wiggler field distribution rather than relying solely on a simplified thin-dipole approximation[9]. These characteristics make accurate and computationally efficient particle tracking through the superconducting wigglers particularly important for reliable beam-dynamics studies.

The CWIGGLER element in ELEGANT employs a modified version of the canonical integration routines developed by Wu et al.[10] and provides an efficient symplectic-tracking approach for wiggler devices. However, for the superconducting wigglers considered in this work, the field representation and end-field treatment available in CWIGGLER do not provide sufficient flexibility to reproduce the actual end-field profiles and satisfy the required matching conditions at the entrance and exit. Bahrdt and Wüstefeld[11] developed a Taylor-expanded generating-function method based on the Hamilton–Jacobi equation to construct fast and flexible symplectic maps for particle tracking through complex three-dimensional undulator fields. Their work also addressed the dynamic field integrals of variably polarizing undulators and proposed passive and active shimming schemes to compensate for their linear and nonlinear effects. However, generating-function method relies heavily on analytical field models. Building on this line of research, Li et al.[12] investigated three symplectic integration schemes for a Robinson wiggler using an analytical representation of its three-dimensional magnetic field and the associated Hamiltonian: the implicit-midpoint Runge–Kutta integrator, the Wu–Forest–Robin (WFR) integrator, and the analytical generating-function method. Although these methods preserve the symplectic structure, their computational cost can be substantial in multi-turn tracking because the magnetic-field derivatives must be evaluated repeatedly at each integration step. In practice, the ftable element in ELEGANT is also commonly used to track particles through interpolated three-dimensional magnetic-field maps. However, conventional field-map interpolation does not explicitly enforce symplecticity, and the resulting numerical transfer map is therefore not guaranteed to satisfy the symplectic condition exactly[13].

Neural networks offer rapid function approximation and repeated inference after a single training procedure, making them suitable surrogate models for the transfer maps of complex magnets. Beam dynamics, however, is not an arbitrary nonlinear mapping. For an ideal conservative system, particle evolution in canonical phase space is governed by Hamiltonian dynamics and symplectic geometric constraints. Even when conventional neural networks achieve small single-step approximation errors[14], repeated application of the learned maps can cause these errors to accumulate, resulting in noticeable orbit deviations. Moreover, conventional neural-network architectures do not generally enforce symplecticity, meaning that their learned maps may fail to preserve the geometric structure of phase space and may introduce nonphysical distortions, such as artificial phase-space contraction or expansion. Therefore, in our approach, a machine-learning model for long-term beam tracking is required to satisfy two distinct conditions: it should accurately approximate the phase-space transfer map at each step, and it should preserve the symplectic structure of the map by construction at the network-architecture level.

The Hamiltonian Neural Network[15] establishes dynamical equations by learning the Hamiltonian, providing an important route to physics-constrained neural-network modeling. For the discrete transfer maps naturally encountered in storage rings, however, directly learning maps that satisfy the symplectic condition is more straightforward. SympNets[16] embeds symplectic transformations into the network architecture so that each elementary layer is a symplectic map and their composition therefore remains symplectic. Building on this idea, the present study uses high-precision ELEGANT tracking data to construct phase-space map samples from magnet entrances to exits. LA-SympNets-based surrogate models are developed for both a simple nonlinear magnet assembly and a superconducting wiggler with a complex three-dimensional magnetic field, and their applicability to multi-turn and multi-particle tracking is verified.

## II. METHODS

The transverse canonical phase-space vector considered in this study is defined as $z = (q, p)^T$, where $q = (x, y)^T$ and $p = (p_x, p_y)^T$. The LA-SympNet adopted in this work is constructed through the alternating composition of linear and activation modules[16]. Each linear module consists of five elementary linear symplectic shear sublayers, which update the position or canonical momentum coordinates while keeping the other coordinates unchanged. The two

*Contact author: zhangql@sari.ac.cn

types of linear transformations are parameterized by symmetric matrices, as defined in

$$L_{up}\begin{pmatrix} q \\ p \end{pmatrix} = \begin{pmatrix} I & S \\ 0 & I \end{pmatrix}\begin{pmatrix} q \\ p \end{pmatrix} + b = \begin{pmatrix} q + Sp \\ p \end{pmatrix} + b, \quad (1)$$

and

$$L_{low}\begin{pmatrix} q \\ p \end{pmatrix} = \begin{pmatrix} I & 0 \\ S & I \end{pmatrix}\begin{pmatrix} q \\ p \end{pmatrix} + b = \begin{pmatrix} q \\ Sq + p \end{pmatrix} + b. \quad (2)$$

The activation modules introduce nonlinear transformations through element-wise activation functions embedded in symplectic shear maps, as described in

$$N_{up}\begin{pmatrix} q \\ p \end{pmatrix} = \begin{pmatrix} I & \sigma_a \\ 0 & I \end{pmatrix}\begin{pmatrix} q \\ p \end{pmatrix} = \begin{pmatrix} q + diag(a)\sigma(p) \\ p \end{pmatrix}, \quad (3)$$

and

$$N_{low}\begin{pmatrix} q \\ p \end{pmatrix} = \begin{pmatrix} I & 0 \\ \sigma_a & I \end{pmatrix}\begin{pmatrix} q \\ p \end{pmatrix} = \begin{pmatrix} q \\ diag(a)\sigma(q) + p \end{pmatrix}. \quad (4)$$

Here, $a$ is a trainable parameter vector. In this study, the hyperbolic tangent function, $\sigma(u) = tanh(u)$, is adopted as the activation function. The network comprises 40 linear modules, with five elementary linear shear sublayers in each module and activation modules interleaved between successive linear modules. Since both the linear shear transformations and the nonlinear activation modules preserve symplecticity, their composition also preserves symplecticity. Consequently, the Jacobian matrix of the overall network map, denoted by $D\Phi$, satisfies

$$(D\Phi)^T J(D\Phi) = J, \quad (5)$$

where $J$ is the canonical symplectic matrix defined as

$$J = \begin{pmatrix} 0 & I_2 \\ -I_2 & 0 \end{pmatrix}. \quad (6)$$

Thus, the overall network map satisfies the symplectic condition by construction. The overall network architecture is illustrated in FIG 1.

The network is implemented in PyTorch[17], while its parameters are optimized using the L-BFGS-B algorithm[18,19] through the SciPy optimization interface. The mean absolute error (MAE) between the predicted and reference phase-space coordinates is used as the loss function. During optimization, the flattened network parameters are passed to PyTorch for weight assignment and computation of the loss and its gradient, which are returned to SciPy for optimization (jac=True). The L-BFGS-B optimizer is configured with maximum iteration and function evaluation limits of 50,000 (maxiter = 50,000, maxfun = 50,000), and convergence tolerances of ftol = 1e-15 and gtol = 1e-15.

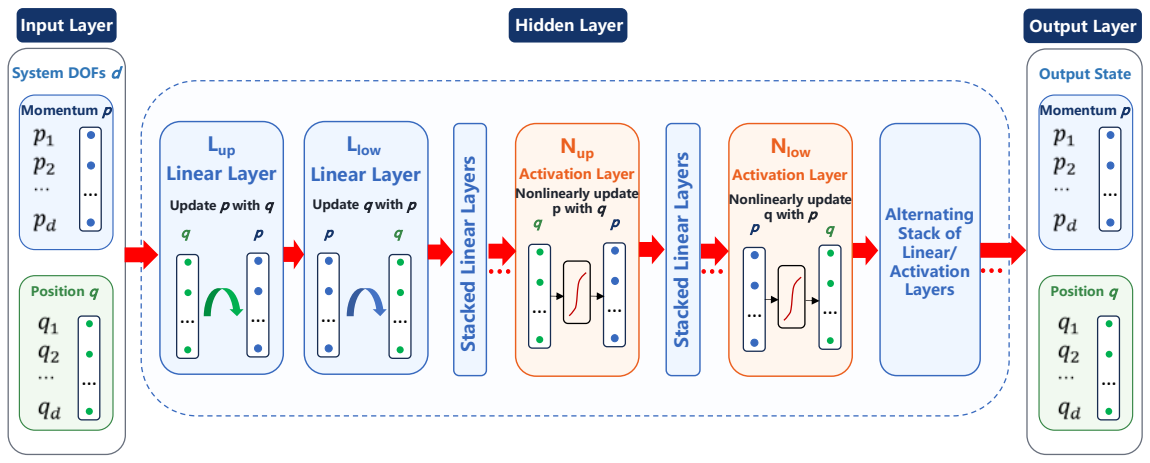

FIG 1. Architecture of the LA-SympNets.

For the simple nonlinear periodic focusing structure consisting of a FODO cell with an inserted sextupole, supervised input–output pairs were constructed from the four-dimensional transverse phase-space coordinates at the entrance and exit of one lattice period. The learned map describes particle transport through a single FODO period and can be recursively applied by feeding the output coordinates of each period back as the input coordinates for the next period, thereby enabling multi-period particle tracking.

In contrast, for the superconducting wiggler, single-pass tracking data for a multi-particle ensemble were used to construct the entrance–exit coordinate pairs and train the surrogate model to learn the transfer map of an individual wiggler. During storage-ring tracking, the predicted output coordinates at the wiggler exit are propagated through the intervening lattice elements using ELEGANT until the particles reach the entrance of the next wiggler element, where the surrogate model is applied again. This process is repeated throughout the storage ring and over successive turns. The resulting phase-space distributions and corresponding betatron tunes are compared with those obtained from the reference ELEGANT tracking.

## III. RESULTS AND DISCUSSION

### A. SympNets surrogate model for a simple nonlinear magnetic lattice

A FODO lattice is a typical periodic focusing structure in which the transverse beam dynamics is predominantly linear in the absence of nonlinear magnetic elements. To introduce nonlinear effects into the transverse phase-space dynamics and evaluate the model's ability to learn nonlinear transport, a sextupole is incorporated into the FODO lattice. The resulting lattice configuration is illustrated in FIG 2. Multi-turn tracking data are generated using ELEGANT, yielding approximately 10,000 input–output pairs. The resulting dataset is divided into training and test sets, with 90% of the samples used for training and the remaining 10% for testing. Since ELEGANT represents transverse motion using position and slope coordinates rather than canonical coordinates, the canonical transverse momenta are calculated from the ELEGANT output coordinates according to the following relations:

$$p_x = \frac{x'(1+\delta)}{\sqrt{1 + x'^2 + y'^2}}, \quad p_y = \frac{y'(1+\delta)}{\sqrt{1 + x'^2 + y'^2}}. \quad (7)$$

The model is trained to learn the four-dimensional entrance-to-exit map of the entire magnet lattice.

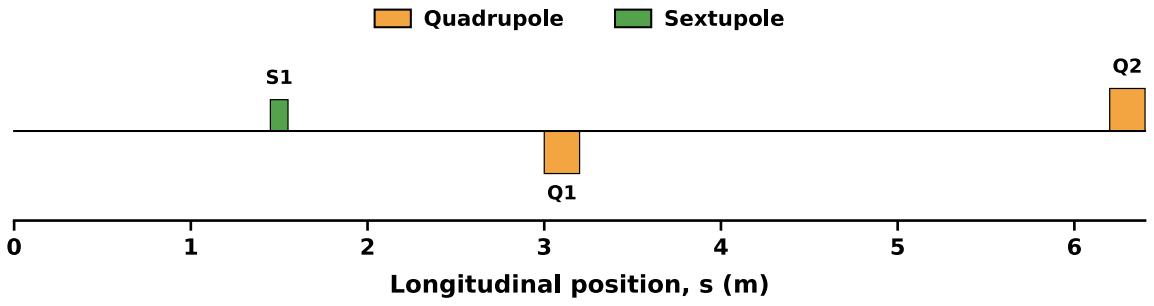

FIG 2. The lattice configuration of a FODO structure with a sextupole.

*Contact author: zhangql@sari.ac.cn

On the test set, the network predictions are highly consistent with the tracking results obtained from ELEGANT. The normalized root-mean-square errors (NRMSE) for each phase-space variable is calculated by normalizing the RMSE with the corresponding range of the reference values, defined as the difference between their maximum and minimum values. The resulting NRMSEs for $x, y, p_x$ and $p_y$ are 0.01%, 0.01%, 0.01% and 0.02%, respectively. Next, the surrogate model is used to simulate two particles with initial positions $(x, y)$ = (2 mm, 2 mm) and $(x, y)$ = (5 mm, 0.5 mm), respectively. The output of each evaluation is used as the input for the next evaluation, and this procedure is iterated 1,000 times. Meanwhile, ELEGANT tracking of the same initial particles is also iterated 1,000 times. The horizontal and vertical betatron tunes are extracted from the tracking data using the Numerical Analysis of Fundamental Frequencies (NAFF) method[20]. The results show that the two methods yield highly consistent phase-space distributions, with betatron tune differences on the order of $10^{-5}$. The resulting phase-space trajectories and corresponding tune spectra obtained from the two models are compared in FIG 3 and FIG 4.

These results demonstrate that, for a FODO structure with a sextupole, the SympNets surrogate model can accurately approximate the one-turn phase-space transfer map and can be recursively applied to perform multi-turn particle tracking.

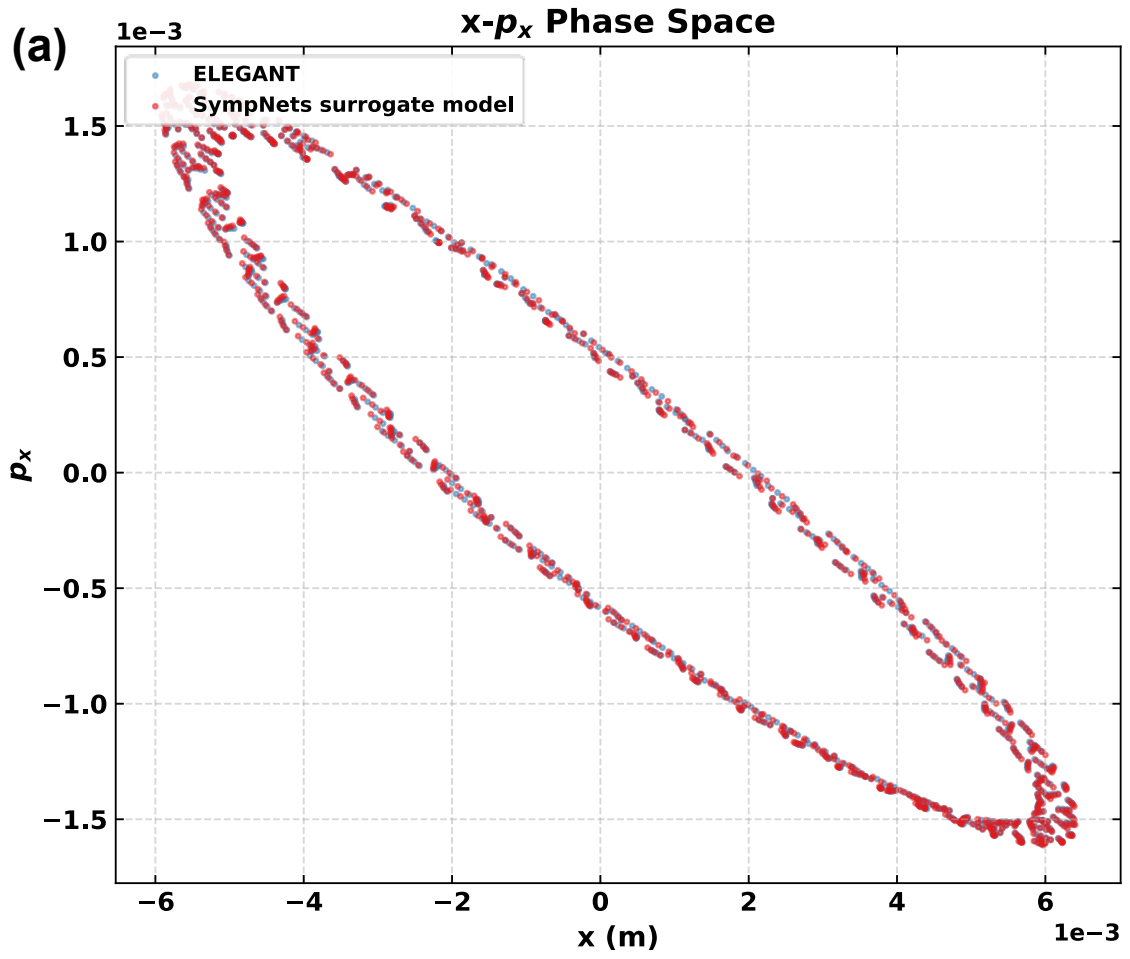

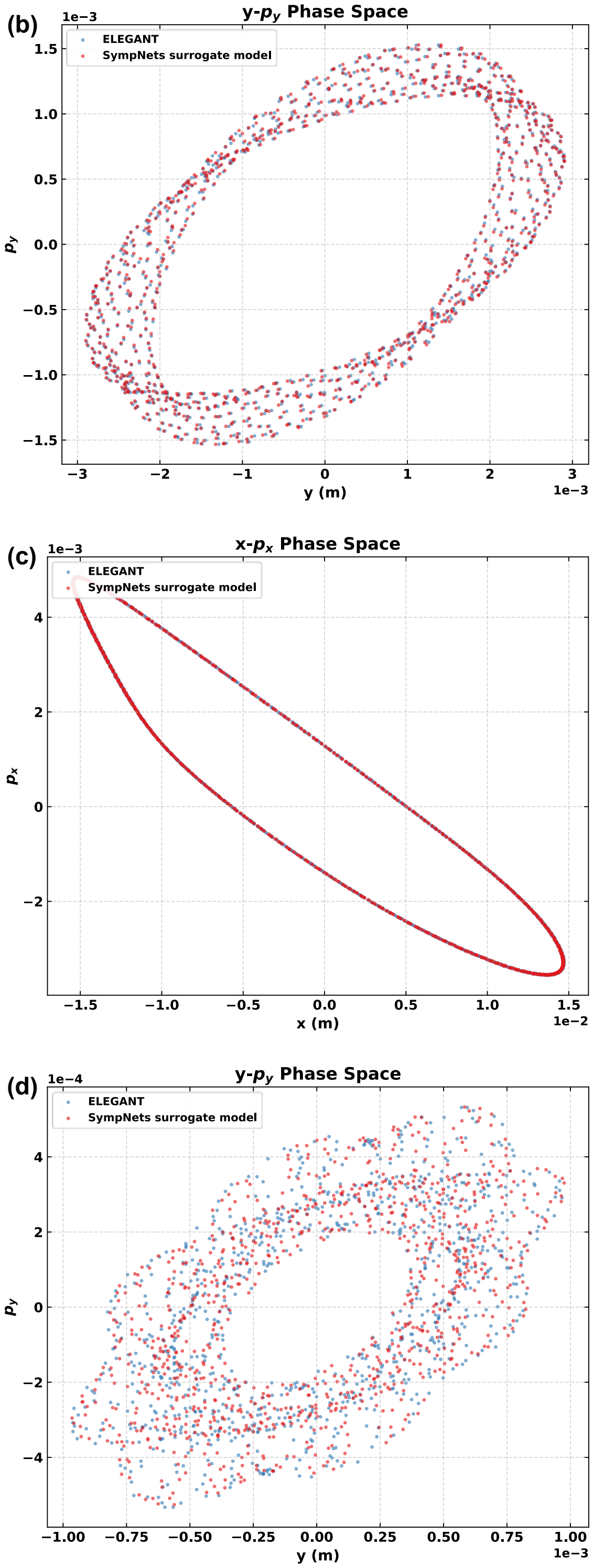

FIG 3. Comparison of transverse phase-space trajectories obtained using ELEGANT (blue dots) and the SympNets surrogate model (red dots) over 1,000 iterations. (a) Horizontal $(x, p_x)$ and (b) vertical $(y, p_y)$ phase-space trajectories for the initial transverse position $(x, y)$ = (2 mm, 2 mm). (c) Horizontal $(x, p_x)$ and (d) vertical $(y, p_y)$ phase-space trajectories for the initial transverse position

*Contact author: zhangql@sari.ac.cn

$(x, y)$ = (5 mm, 0.5 mm).

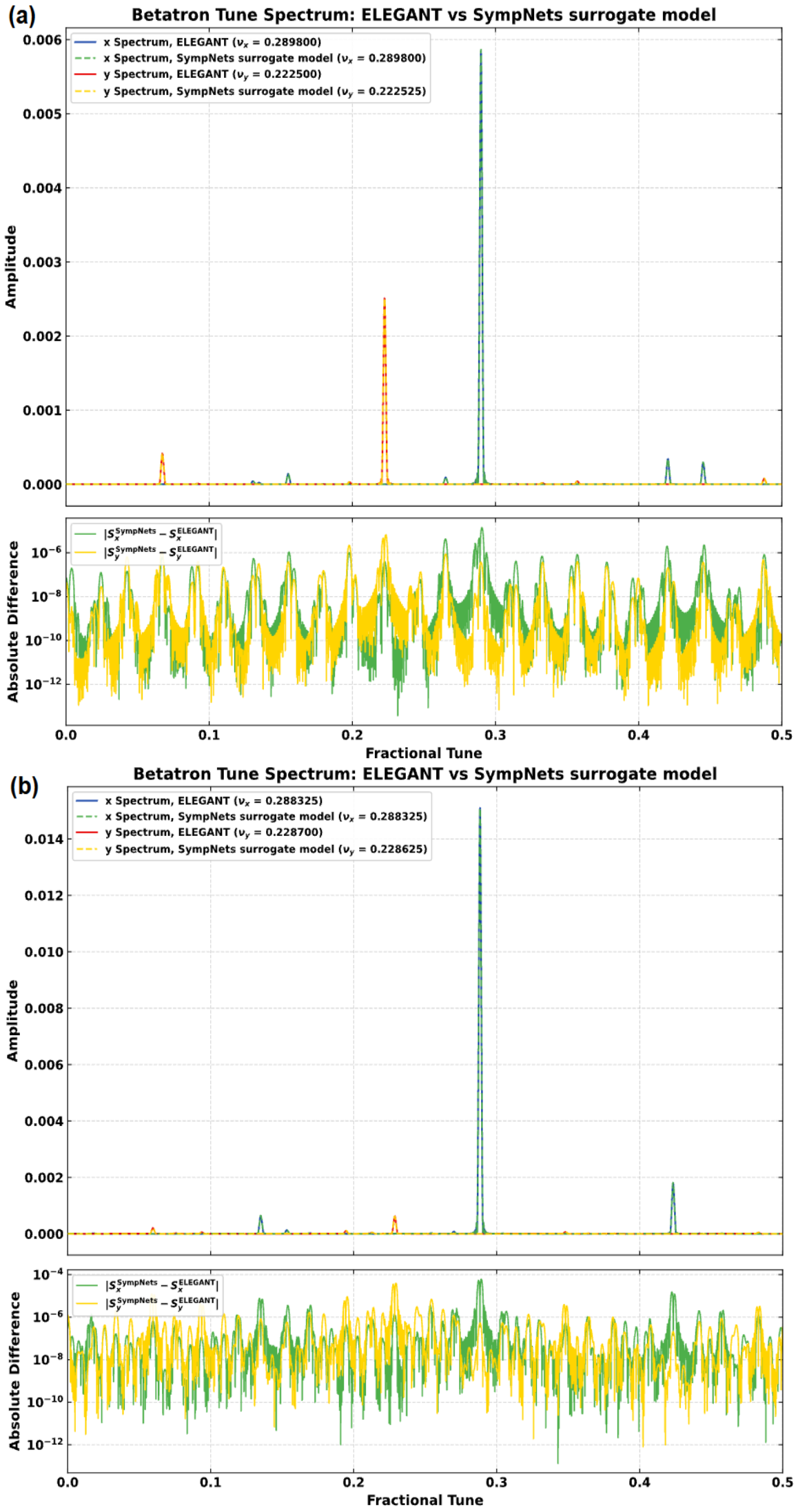

FIG 4. Comparison of horizontal and vertical betatron tune spectra obtained using ELEGANT (solid lines) and the SympNets surrogate model (dashed lines). (a) Tune spectra for the initial transverse position $(x, y)$ = (2 mm, 2 mm). (b) Tune spectra for the initial transverse position $(x, y)$ = (5 mm, 0.5 mm).

## B. SympNets surrogate model for the complex magnetic field of a superconducting wiggler

The lattice configuration of the coherent light source considered in this study is shown in FIG 5, where one complete superperiod is displayed; the full ring comprises four superperiods. The optimized lattice provides a horizontal natural emittance of 0.795 nm·rad and horizontal and vertical damping times of 1.46 ms[9]. T he superconducting wiggler installed in this lattice has a total magnetic length of 1.885 m and consists of 14.5 periods, with a peak magnetic field of 6.3135 T. The three-dimensional magnetic-field distribution of the wiggler is described using a Halbach expansion, which provides the three field components, $B_x$, $B_y$ and $B_z$, as functions of the spatial coordinates $(x,y,z)$. Assuming that the electron beam travels along the midplane $y = 0$, the $B_x$ and $B_z$ components vanish, leaving only the vertical component $B_y$. To ensure achromatic and transparent passage through the wiggler, the peak magnetic fields of the end poles are adjusted such that both the first and second longitudinal integrals of $B_y$ vanish. The first-integral condition eliminates the net horizontal deflection, while the second-integral condition eliminates the residual horizontal displacement at the wiggler exit. Accordingly, FIG 6 shows the distribution of $B_y(x, z)$ in the *x-z* midplane, sampled on a uniform spatial grid with a spacing of 1 mm.

Since the wiggler is an individual magnetic element within the storage-ring lattice rather than a standalone closed lattice, single-pass multi-particle tracking data are used to train the surrogate model. Approximately 28,000 input–output pairs are generated using ELEGANT. At the wiggler entrance, the sampled particles span the transverse phase-space ranges of $x, y \in [-10,10]$ mm and $x', y' \in [-0.06,0.06]$, where $x'$ and $y'$ denote the dimensionless transverse slopes. Each input–output pair consists of the four-dimensional transverse phase-space coordinates at the wiggler entrance and exit, respectively. The resulting dataset is divided into training and test sets in a 9:1 ratio.

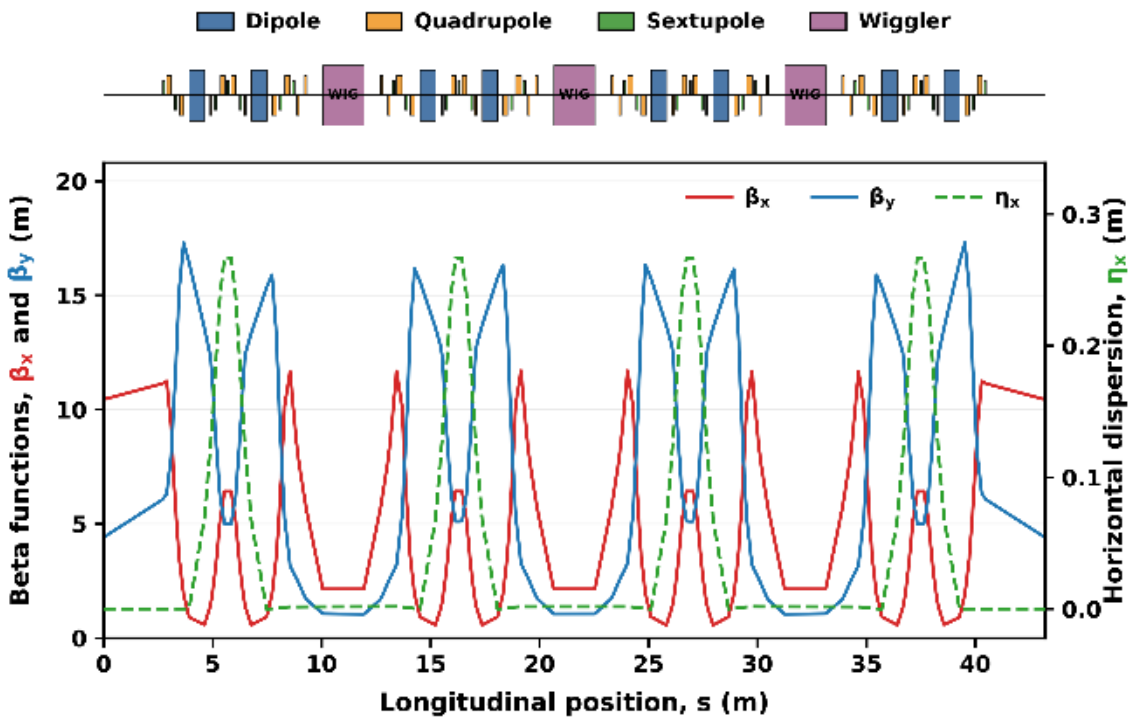

FIG 5. One complete superperiod of the lattice configuration of the coherent light source.

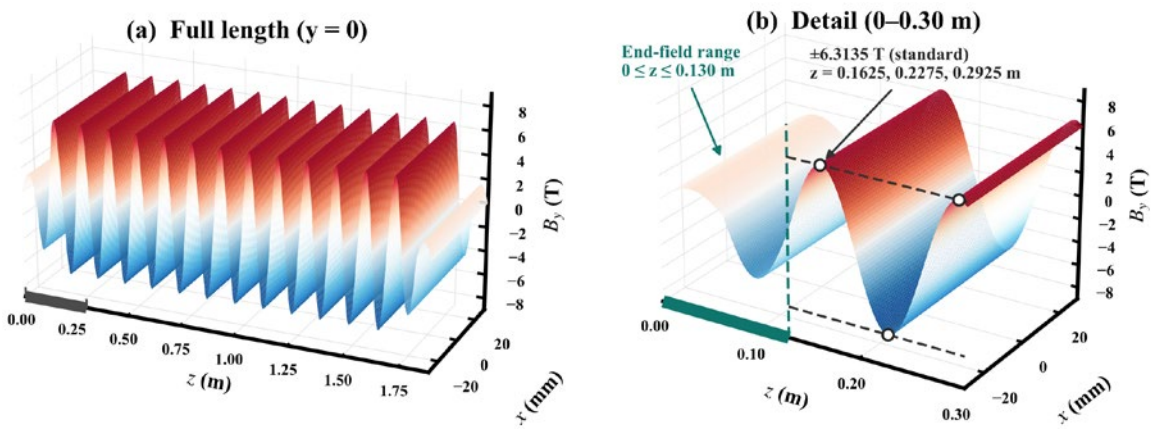

FIG 6. Three-dimensional surface representation of the vertical magnetic-field component $B_y(x, z)$ in the midplane $y = 0$ of the superconducting wiggler: (a) full-length view (0–1.885 m); (b) enlarged view of the region from 0 to 0.3 m.

On the test set, the network predictions agree closely with the reference tracking results obtained using the ftable element in ELEGANT, which interpolates the tabulated three-dimensional magnetic field. The NRMSE for each phase-space variable is calculated by normalizing the RMSE with the corresponding range of the reference values, defined as the difference between their maximum and minimum values. The resulting NRMSEs for $x, y, p_x$ and $p_y$ are 0.03%, 0.09%, 0.03% and 0.12%, respectively.

*Contact author: zhangql@sari.ac.cn

To further evaluate the performance of the surrogate model in the storage-ring lattice, the trained SympNets model is incorporated into the lattice to replace the ftable-based tracking of the superconducting wiggler elements. Its performance is evaluated by comparison with the reference lattice using the original ftable representation. Two representative initial transverse positions are considered: $(x, y)$ = (2 mm, 2 mm) and $(x, y)$ = (5 mm, 0.5 mm). For each initial condition, particles are tracked for 1,000 turns using both models. The results show that the two methods yield highly consistent phase-space distributions. Next, the horizontal and vertical betatron tunes are extracted from the turn-by-turn tracking data using the NAFF. For the initial transverse position $(x, y)$ = (2 mm, 2 mm), the betatron tunes obtained using the ftable and SympNets surrogate models are (0.1456,0.2377) and (0.1443, 0.2370), respectively. The corresponding absolute tune differences are $1.3 \times 10^{-3}$ in the horizontal plane and $7.0 \times 10^{-4}$ in the vertical plane. For the initial transverse position $(x, y)$ = (5mm, 0.5 mm), the corresponding tune values are (0.1331, 0.2451) and (0.1328, 0.2439), respectively, with absolute differences of $3.0 \times 10^{-4}$ and $1.2 \times 10^{-3}$ in the horizontal and vertical planes. Overall, the tune differences between the two models range from $3.0 \times 10^{-4}$ to $1.3 \times 10^{-3}$, indicating good agreement in the predicted betatron tunes. The resulting phase-space trajectories and corresponding tune spectra obtained from the two models are compared in FIG 7 and FIG 8.

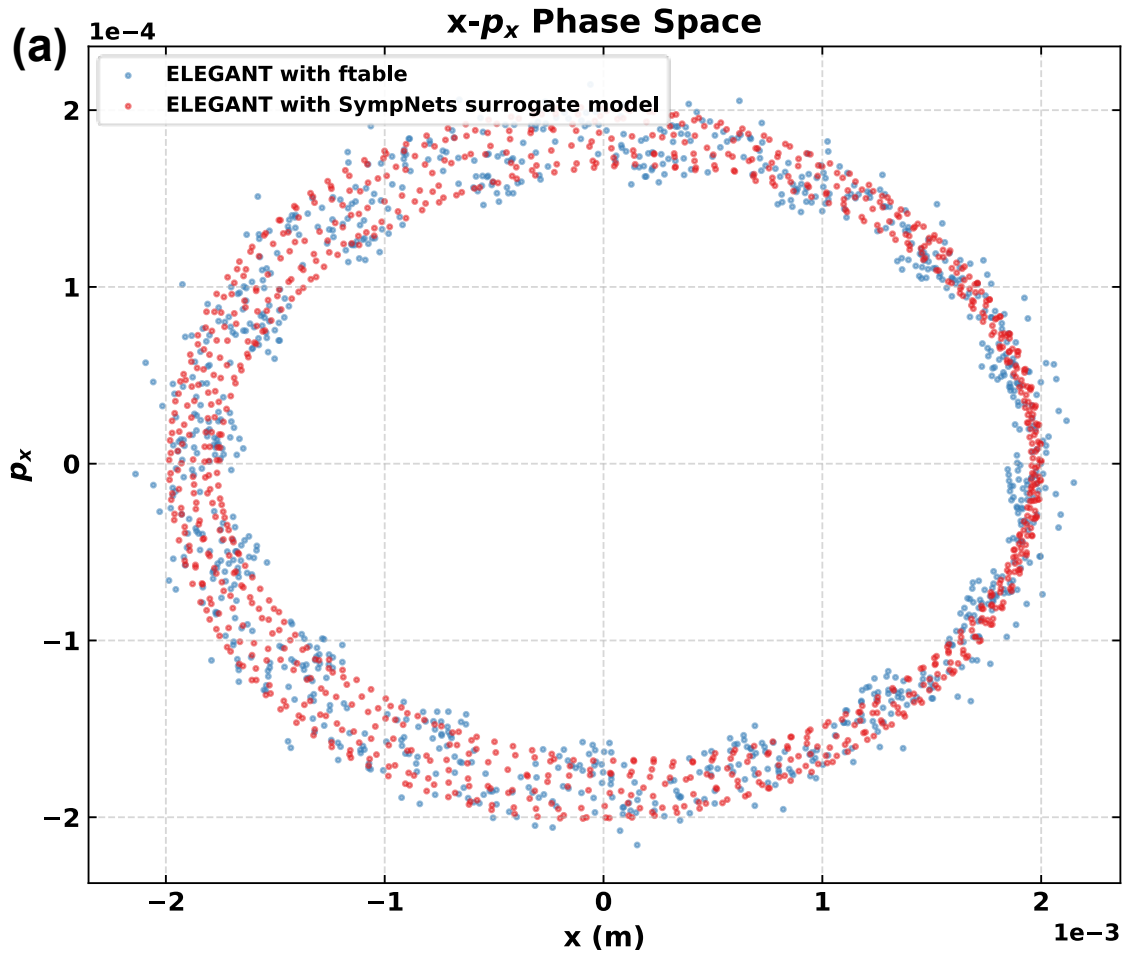

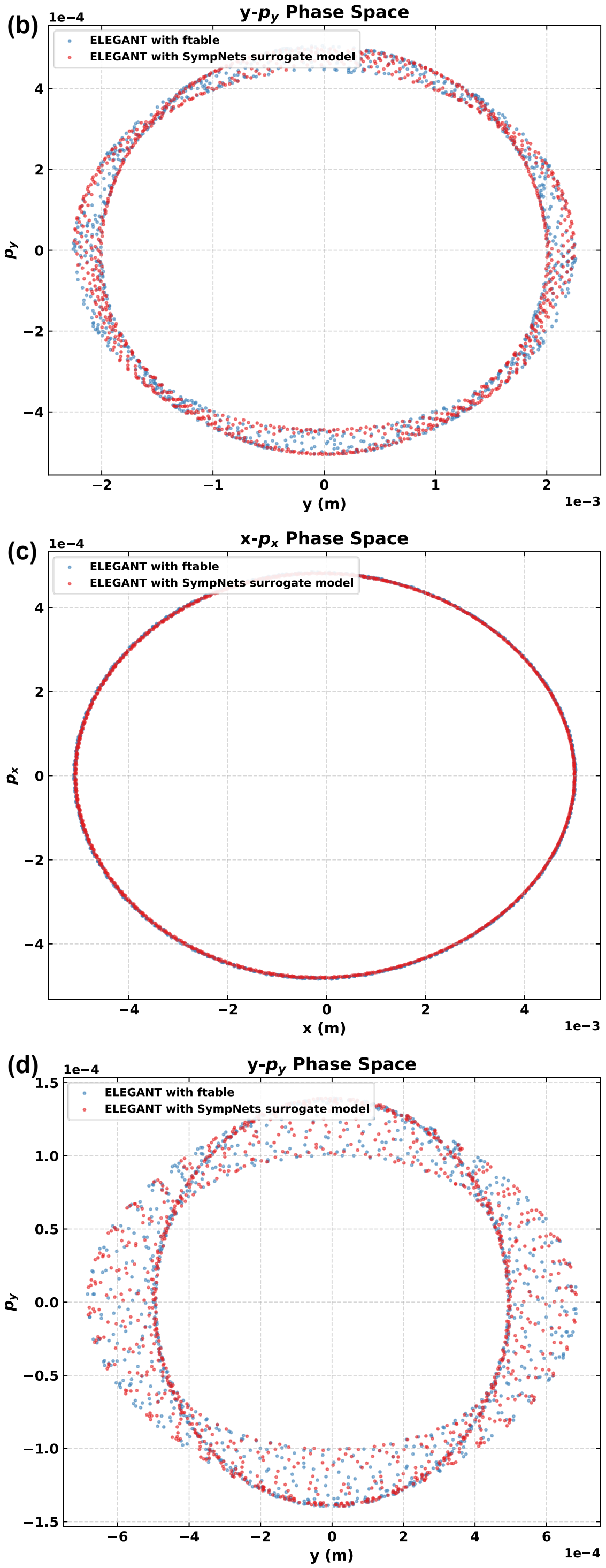

FIG 7. Comparison of transverse phase-space trajectories obtained using ELEGANT with the SympNets surrogate model (red dots) and the ftable model (blue dots) over 1,000 turns. (a) Horizontal $(x, p_x)$ and (b) vertical $(y, p_y)$ phase-space trajectories for the initial transverse position $(x, y)$ = (2 mm, 2 mm). (c) Horizontal $(x, p_x)$ and (d) vertical $(y, p_y)$ phase-space trajectories for the initial transverse position $(x, y)$ = (5 mm, 0.5 mm).

*Contact author: zhangql@sari.ac.cn

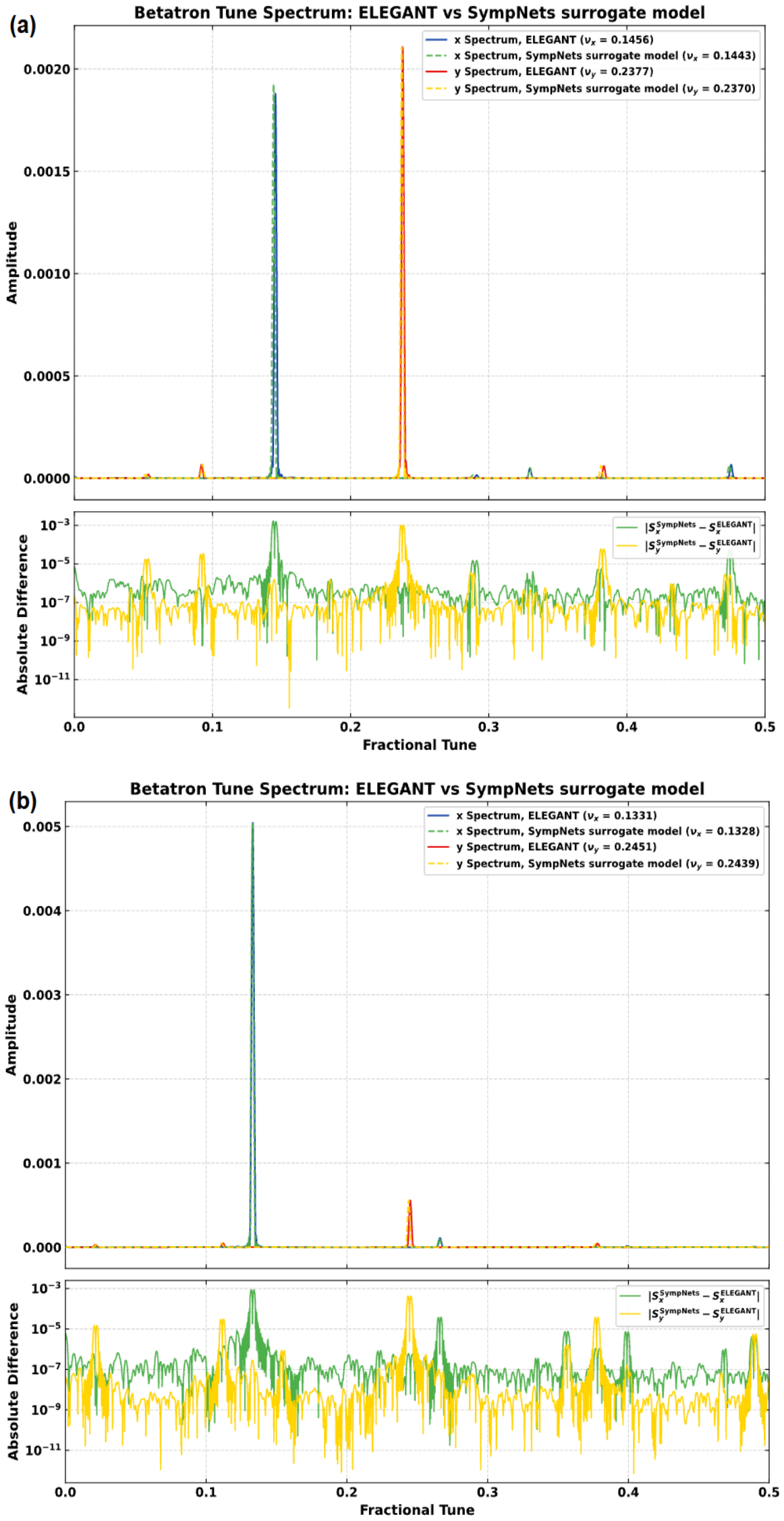

FIG 8. Comparison of horizontal and vertical betatron tune spectra obtained using ELEGANT with the ftable model (solid lines) and the SympNets surrogate model (dashed lines). (a) Tune spectra for the initial transverse position $(x, y)$ = (2 mm, 2 mm). (b) Tune spectra for the initial transverse position $(x, y)$ = (5 mm, 0.5 mm).

These results demonstrate that the SympNets model can accurately reproduce the single-pass phase-space transfer map of an individual superconducting wiggler and can be integrated into the storage-ring lattice as a symplectic surrogate for the corresponding magnetic elements. This enables long-term beam-dynamics simulations of the storage ring while preserving the symplectic structure of the learned maps.

To evaluate the computational efficiency of the proposed approach in practical particle-tracking applications, the total execution times of two ELEGANT-based tracking schemes are compared: conventional tracking using the ftable element and tracking using the SympNets surrogate model as a replacement for the wiggler element. The tests are performed on a desktop computer equipped with an Intel Core i9-14900KF processor. In the SympNets-based tracking scheme, ELEGANT communicates with a persistent inference server through a client. The client transmits particle phase-space coordinates to the server, where the trained SympNets model performs batched inference. The predicted coordinates are then returned to ELEGANT through the client, allowing the tracking process to continue. By maintaining a persistent server, PyTorch and the trained model are initialized only once, avoiding repeated initialization of the deep-learning environment each time the wiggler element is called. The total execution times of the two tracking schemes for 1,000-turn simulations with different particle ensemble sizes are summarized in TABLE 1.

TABLE I. Comparison of computation times for 1,000-turn tracking with different numbers of particles using ftable and the SympNets surrogate model.

| Model / Quantity of particles | 100 | 500 | 1000 | 5000 |
| --- | --- | --- | --- | --- |
| Ftable | 10 min | 52 min | 1 h 43 min | 8 h 59 min |
| SympNets surrogate model | 27 min | 32 min | 39 min | 1 h 34 min |

For small particle ensembles, the overhead associated with model initialization and interprocess communication can offset the computational advantage of neural-network inference. For long-term tracking of large particle ensembles, however, the surrogate model offers higher computational efficiency, while interprocess communication may still contribute to the overall computational overhead, although its relative contribution requires further profiling.

## IV. CONCLUSIONS

Based on the SympNets model, this study develops a surrogate model for nonlinear magnetic elements. The proposed method is first validated using a FODO lattice with an inserted sextupole, where the 1,000-turn tracking results agree closely with those obtained from ELEGANT. Subsequently, the same method is applied to the wiggler with a complex three-dimensional magnetic-field distribution. The trained wiggler surrogate is subsequently incorporated into the storage-ring lattice to replace the corresponding ftable-based tracking. The resulting long-term phase-space distributions and betatron tunes show close agreement with the ftable reference results. Furthermore, multi-particle tracking tests demonstrate that the surrogate model offers a computational-efficiency advantage in the long-term tracking of large particle ensembles. These results demonstrate the feasibility of using SympNets as symplectic surrogate models for the four-dimensional transverse transfer map of wigglers with known magnetic-field distributions, and their application in storage-ring simulations. Beyond the demonstrated computational efficiency, the key advantage of the proposed approach is that symplecticity is guaranteed by the network architecture, providing a structurally consistent phase-space map for repeated application in long-term beam-dynamics simulations.

*Contact author: zhangql@sari.ac.cn

## ACKNOWLEDGMENTS

This work is supported by the Major Municipal Special Project of Shanghai Municipality. The authors would also like to thank Dr. Ji Li and Dr. Yujie Lu for their valuable contributions to this work.

*Contact author: zhangql@sari.ac.cn